\documentclass[conference]{IEEEtran}
\IEEEoverridecommandlockouts
\usepackage{cite}
\usepackage{amsmath,amssymb,amsfonts}
\usepackage{algorithmic}
\usepackage[utf8]{inputenc}
\usepackage[english]{babel}
\usepackage[T1]{fontenc}
\usepackage{graphicx}
\usepackage{enumitem}
\usepackage{tikz}
\usetikzlibrary{positioning,fit,arrows.meta}
\usepackage{booktabs}
\usepackage{array}
\usepackage{microtype}
\usepackage{textcomp}
\usepackage{xcolor}
\usepackage{url}
\usepackage{hyperref}
\usepackage{siunitx}
\usepackage{mathtools}
\usepackage{soul}
\def\BibTeX{{\rm B\kern-.05em{\sc i\kern-.025em b}\kern-.08em
    T\kern-.1667em\lower.7ex\hbox{E}\kern-.125emX}}

\setlist[itemize]{noitemsep, topsep=2pt}

\title{WAM Jam Party: Demonstrating Persistent Collaborative Music-Making in WebXR}

\author{\IEEEauthorblockN{Michel Buffa, Adam Mir-Sadjadi, Samuel Demont,  Yassine Qat, Pierre
Constantin, Florent Robert, Marco Winckler}
\IEEEauthorblockA{\textit{Universit\'e C\^ote d'Azur}\\
France \\
firstname.lastname@univ-cotedazur.fr}
}

\begin{document}

\maketitle

\begin{abstract}
This demonstration presents WAM Jam Party, an open-source WebXR platform for persistent collaborative music-making built upon the Web Audio Modules (WAM) standard. WAM Jam Party serves both as a creative environment and as an extensible research testbed for investigating Persistent Musical Metaverses through three complementary design dimensions: immersive musical interaction, real-time collaboration, and creative space organization.

Participants will collaboratively construct modular audio graphs using a large ecosystem of interoperable Web Audio Modules, including VR-native musical instruments, AI-assisted musical generators based on Google Magenta, virtual synthesizers, physics-based percussion instruments, spatial audio processors, audio effects, and audio-reactive visual components. The demonstration also showcases collaborative editing, workspace awareness, acoustic territories, configurable collaborative roles, persistent projects and sessions, and seamless distributed persistence, allowing users to leave and rejoin shared musical environments without explicit save operations.

The demonstration will be conducted using multiple Meta Quest headsets connected through a low-latency Wi-Fi 6 network. One participant's immersive view and spatial audio will be streamed live to a large display, enabling the audience to follow collaborative interactions while experiencing the expressive, collaborative, and persistent capabilities of WAM Jam Party.
\end{abstract}


\section{Introduction}

Recent advances in WebXR, low-latency networking, and Web Audio technologies have considerably expanded the possibilities for Collaborative Music-Making (CMM) in immersive environments. A growing body of work has demonstrated the expressive potential of Virtual Reality for musical performance, composition, improvisation, and education through immersive Digital Musical Instruments (DMIs), gesture-to-sound mappings, modular audio environments, and collaborative virtual spaces~\cite{exa,cakmak_networked_2016,patchxr_patchworld_2022,reallyinteractive_virtuoso_2022,opensoundlab,boem_it_2024,serafin_mapping_2020}. More recently, the concept of the Musical Metaverse has emerged as a broader vision of persistent virtual environments where musicians, educators, researchers, and audiences can meet, create, rehearse, perform, and share musical experiences over extended periods~\cite{turchet_musical_2023,boem_imagining_2025}. These developments suggest that immersive technologies may evolve from isolated performance tools into sustainable collaborative musical ecosystems.

However, most existing Musical XR systems have been designed to explore specific interaction techniques, individual instruments, or particular collaborative scenarios. While these contributions have significantly advanced immersive musical interaction, comparatively fewer platforms allow researchers and musicians to experiment with a broad ecosystem of interoperable instruments, audio processors, visualization modules, AI-assisted musical tools, and collaborative mechanisms within a single persistent environment. Such experimental platforms are essential not only for evaluating new interaction techniques but also for comparing alternative instrument designs, studying collaborative workflows, and rapidly prototyping future Musical Metaverse applications.

To address this need, we present WAM Jam Party, an open-source WebXR platform built upon the Web Audio Modules (WAM) standard~\cite{buffa_ten_2025}. WAM Jam Party is designed as an extensible research and experimentation platform where users can collaboratively construct modular audio graphs from interoperable Web Audio Modules, explore immersive musical instruments, experiment with collaborative editing mechanisms, and organize long-term creative activities through persistent collaborative workspaces. This demonstration showcases these capabilities through a live multi-user setup allowing attendees to directly experience collaborative music-making in an immersive WebXR environment.

\section{Experiencing the Three Dimensions of Persistent Musical Metaverses}

The demonstration is organized around the three complementary design dimensions introduced in our framework for Persistent Musical Metaverses~\cite{buffa_persistent_2026}. Rather than presenting these concepts theoretically, attendees will experience them directly through collaborative musical activities inside WAM Jam Party.

\subsection{Interaction}

\begin{figure}[h]
\centering
\includegraphics[width=\columnwidth]{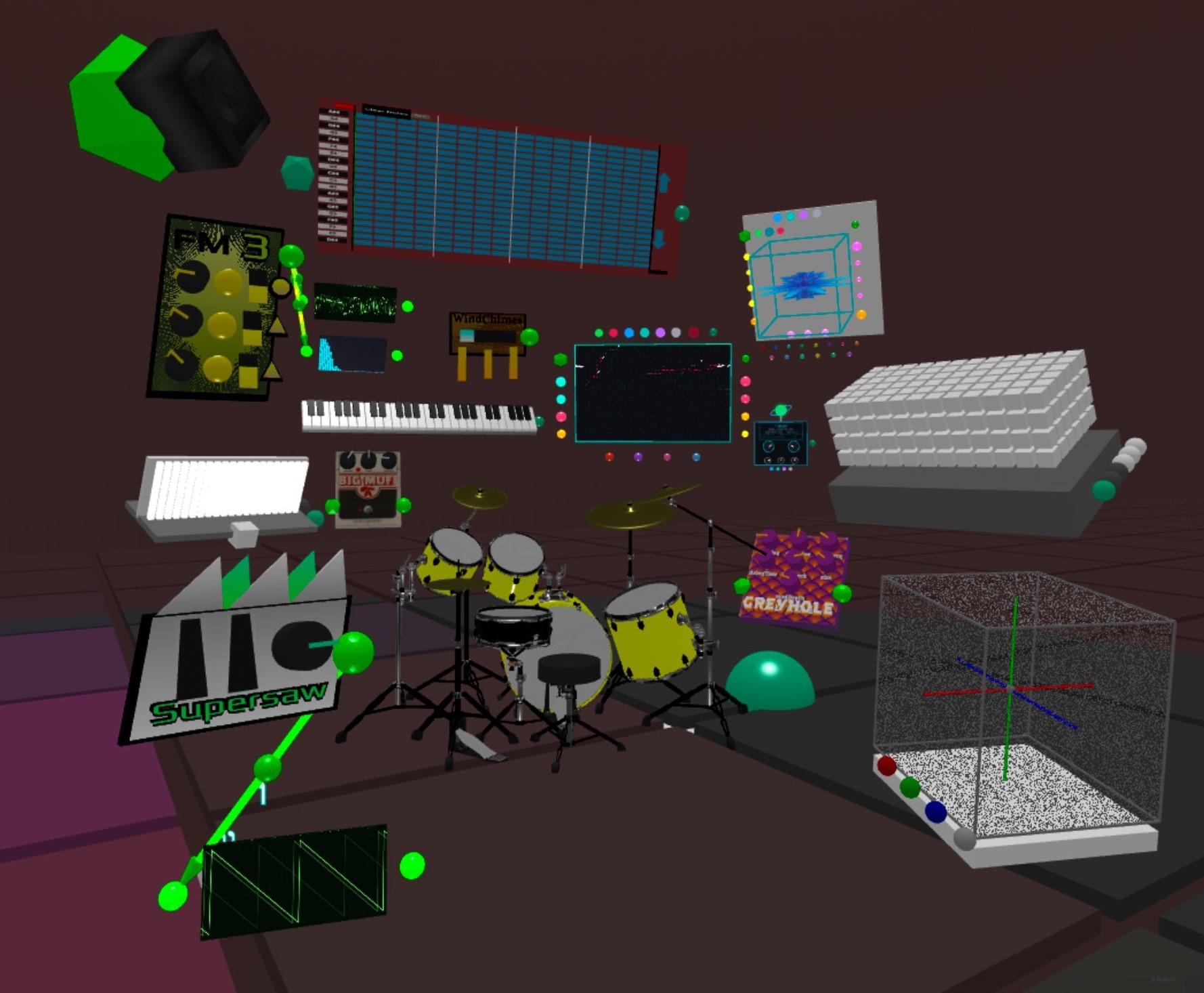}
\caption{Interactive instrument, generator and effect modules sample. From top to bottom and left to right: Output speaker, Pianoroll, Superformula 3D, FM3, Oscilloscope, Fourier transform visualizer, Windchimes, Live Piano, Fluid field, AI melody generator, 3D Piano, Large Harp, Big Muff, XR Drumkit, Grey Hole, Supersaw, XYZ Cube.}
\label{fig:interaction}
\end{figure}

Participants will collaboratively construct modular audio graphs from a large ecosystem of interoperable Web Audio Modules (WAMs). The demonstration includes immersive VR-native instruments such as a 3D piano, 3D harp, maracas, and two virtual drum kits, including one driven by the Havok physics engine. Visitors will also experiment with gesture-controlled instruments based on gesture-to-sound mappings, AI-assisted musical generators relying on Google Magenta, classic virtual synthesizers (including a recreation of the Prophet V), physical modelling synthesis, drum samplers, continuous sound generators, and an extensive collection of DSP effects including reverberation, delay, chorus, flanger, distortion, filtering, and spatial audio processors. Audio-reactive ISF shader modules will also illustrate how visual rendering can be integrated into modular musical workflows. Figure~\ref{fig:interaction} illustrates a non-exhaustive sample of interactive modules available while Figure~\ref{fig:collaboration} additionally shows a working audio chain with an ISF shader displayed onto a sphere in the background.

\subsection{Collaboration}

\begin{figure}[h]
\centering
\includegraphics[width=\columnwidth]{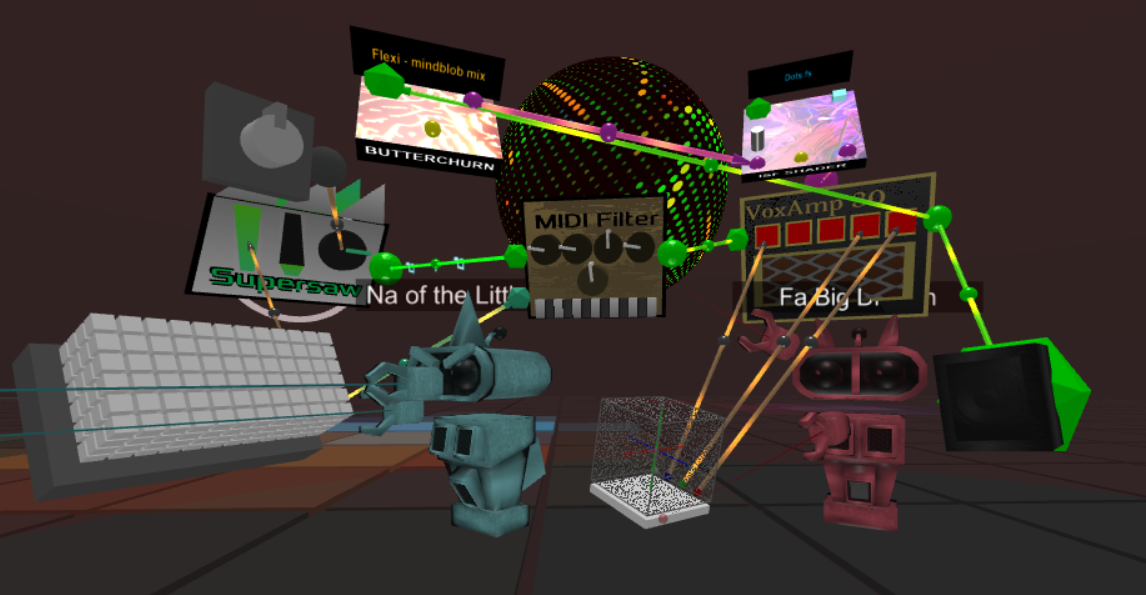}
\caption{Two users collaborating on a typical audio chain. For readability, the graph has been arranged in a compact configuration; real-world projects generally span a wider horizontal workspace.}
\label{fig:collaboration}
\end{figure}

The demonstration will showcase real-time collaborative editing of shared modular audio graphs by several simultaneous users. Participants will manipulate musical components concurrently, communicate through low-latency spatial voice communication, and experience workspace awareness through synchronized avatars and shared object manipulation. The demonstration will further illustrate configurable collaborative roles and acoustic territories, allowing several musical activities to coexist naturally inside the same virtual environment while preserving fluid transitions between individual and collective creative work. Figure~\ref{fig:collaboration} shows two users collaborating on a shared audio graph.

\subsection{Creative Space Organization and Persistence}

\begin{figure}[h]
\centering
\includegraphics[width=\columnwidth]{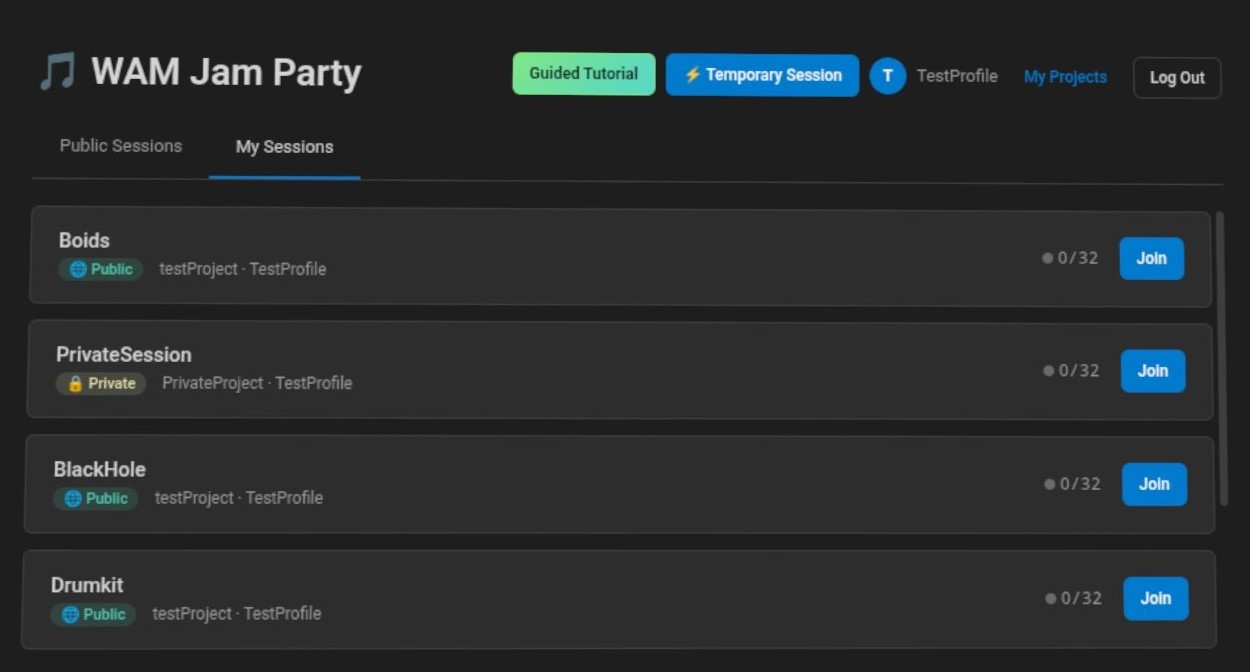}
\caption{WAM Jam Party's sessions list navigation menu.}
\label{fig:organisation}
\end{figure}

Finally, attendees will experience how persistent projects and collaborative sessions support long-term musical activities. WAM Jam Party continuously synchronizes and transparently persists the complete collaborative state of the environment without requiring explicit save operations. Participants will be able to freely join and leave collaborative sessions, reload the application, or reconnect after interruptions while recovering the latest shared state, including modular audio graphs, instrument parameters, spatial layouts, collaborative roles, and project organization. This distributed persistence enables creative activities to continue naturally across successive sessions. Attendees will navigate between persistent workspaces through the sessions list menu shown in Figure~\ref{fig:organisation} and can manage sessions they own.

\section{Demonstration Setup}

The demonstration is designed as a hands-on collaborative experience involving several Meta Quest headsets connected to the same low-latency Wi-Fi~6 network. Rather than observing prerecorded scenarios, attendees will directly participate in collaborative music-making sessions by manipulating virtual instruments, constructing modular audio graphs, experimenting with immersive interaction techniques, and jointly organizing persistent musical workspaces.

To improve the accessibility of the demonstration for the audience, the viewpoint of one participant will be continuously streamed to a large display together with the corresponding low-latency audio output. This live projection enables spectators to follow the immersive experience, observe collaborative interactions between participants, and understand how modular audio graphs evolve during the session.

The demonstration is intended to accommodate both novice and experienced users. Participants will be free to explore the platform by following a guided tutorial, creating their own musical patches, experimenting with different interaction techniques, or joining ongoing collaborative sessions. Throughout the demonstration, attendees will be encouraged to leave and rejoin sessions, modify shared projects simultaneously, and observe the platform's distributed persistence, which continuously synchronizes and transparently restores the collaborative state without requiring explicit save operations. These scenarios illustrate how WAM Jam Party supports long-term collaborative musical activities while remaining entirely browser-based and open source.

\section{Conclusion}

WAM Jam Party is intended not only as a collaborative music platform but also as an open experimental infrastructure for the Musical XR community. Its browser-based architecture, reliance on open Web standards, and modular design make it suitable for rapidly integrating and evaluating new Digital Musical Instruments, interaction techniques, collaborative services, and creative workflows within persistent virtual environments. We believe that openly available platforms of this kind can improve the reproducibility, comparability, and dissemination of research on Collaborative Music-Making, while lowering the barrier to experimentation for researchers, educators, musicians, and students.
\section{Availability}

The platform is publicly available online\footnote{\href{https://wamjamparty.i3s.univ-cotedazur.fr/}{https://wamjamparty.i3s.univ-cotedazur.fr/}}
and its source code is available on GitHub\footnote{\href{https://github.com/doriangirard9/musical-multiverse-vr}{https://github.com/doriangirard9/musical-multiverse-vr}}.

\section*{Acknowledgments}

This work was supported by the French government, through the
France 2030 investment plan managed by the National Research
Agency (ANR), under the ``UCA DS4H'' project, reference
ANR-17-EURE-0004.

\bibliographystyle{abbrv}
\bibliography{bibliography_persistent,papers,SteeringBehaviorsAndML}

\end{document}